\documentclass[11pt]{article}
\usepackage[utf8]{inputenc}
\usepackage{amsfonts}
\usepackage{amsmath}
\usepackage{amssymb}
\usepackage{indentfirst}
\usepackage{graphicx}
\usepackage[colorlinks]{hyperref}
\usepackage{colortbl}
\usepackage{microtype}
\usepackage[normalem]{ulem}

\usepackage[numbers, sort, compress]{natbib}
\definecolor{PineGreen}{cmyk}{0.92, 0, 0.59, 0.25}
\definecolor{blue-violet}{rgb}{0.54, 0.17, 0.89}

\numberwithin{equation}{section}
\textwidth
162mm
\textheight
228mm
\topmargin
-7mm
\headheight
0mm
\oddsidemargin
0mm
\evensidemargin
0mm
\abovecaptionskip
=
0.0mm

\allowdisplaybreaks

\usepackage{slashed}
\usepackage{amsmath, dsfont, xfrac}

\usepackage[normalem]{ulem}

\usepackage{graphicx}
\usepackage{dcolumn}
\usepackage{bm}
\usepackage{hyperref}
\usepackage[mathlines]{lineno}
\usepackage{xcolor}
\usepackage[makeroom]{cancel}
\usepackage{upgreek}

\usepackage{color}
\usepackage{graphicx}
\usepackage{mathtools, slashed}

\definecolor{dgr}{RGB}{0,100,0}

\definecolor{PineGreen}{cmyk}{0.92, 0, 0.59, 0.25}

\def\be{\begin{equation}}
\def\ee{\end{equation}}
\def\bea{\begin{eqnarray}}
\def\eea{\end{eqnarray}}

\def\eg{\textit{e.g. }}

\def
\half{{spin-$\frac{1}{2}$ }}
\def
\tralf{{spin-$\frac{3}{2}$ }}

\def\spartial
{\slashed{\partial}}

\begin{document}

\baselineskip=18pt 
\baselineskip 0.6cm
\begin{titlepage}
\vskip 4cm

\begin{center}
\LARGE{\textbf{Dynamical degrees of freedom in the \\[2mm] Rarita--Schwinger model}}
\par
\end{center}{\LARGE \par}

\begin{center}
\vspace{1cm}
\textbf{L. Andrianopoli}$^{\star,\circ}$, 
\textbf{L. Ravera}$^{\star,\circ,\diamond}$, \textbf{M. Valenzuela}$^{\flat,\sharp}$,
\textbf{J. Zanelli}$^{\flat,\sharp}$ \small
\begin{center}
\today
\end{center}
$^{\star}$Politecnico di Torino (PoliTo), C.so Duca degli Abruzzi 24,
10129 Torino, Italy. \\[2mm]
$^{\circ}$Istituto Nazionale di Fisica Nucleare (INFN), Section of
Torino, Via P. Giuria 1, 10125 Torino, Italy. \\[2mm]
$^{\diamond}$Grupo de Investigaci\'{o}n en F\'{i}sica Te\'{o}rica, Universidad Cat\'{o}lica De La Sant\'{i}sima Concepci\'{o}n, Av. Alonso de
Ribera 2850, Concepci\'{o}n, B\'{i}o B\'{i}o, Chile. \\[2mm]
$^{\flat}$Facultad de Ingeniería, Universidad
San Sebastián, Valdivia, Chile. \\[2mm]
$^{\sharp}$Centro de Estudios Cient\'{i}ficos (CECs), Arturo Prat 514,
Valdivia, Chile. \\[5mm]
\footnotesize \texttt{laura.andrianopoli@polito.it}, 
\texttt{lucrezia.ravera@polito.it}, \texttt{mauricio.valenzuela@uss.cl},
\texttt{z@cecs.cl}
\par
\end{center}

\vskip 26pt

\begin{abstract}
We examine the propagating degrees of freedom in the massless Rarita--Schwinger model. Through independent and complementary analyses --Lagrangian and Hamiltonian methods, explicit solutions, computation of the energy-momentum tensor and application of the Pauli–Lubanski operator-- we show that the pure Rarita--Schwinger system propagates \(\pm 1/2\) helicities, beyond the well known $\pm 3/2$ ones. Out of the spin $3/2 \oplus 1/2 \oplus 1/2$ off-shell content, gauge-fixing removes one spin-\(1/2\) sector, but the other spin-\(1/2\) branch remains. The four remaining propagating helicities contribute to the energy-momentum tensor. Eliminating the remaining physical spin-\(1/2\) branch would require an additional restriction, which is not needed to ensure deterministic evolution. 

\end{abstract}

\end{titlepage}
\newpage
{\baselineskip=12pt \tableofcontents{}}

\section{Introduction}
\label{Introduction}

The dynamics of the massless Rarita--Schwinger (RS) system is a hybrid that combines features of an Abelian one-form and a spinor field. It has a first-order Lagrangian --like the one for the Dirac field-- and exhibits a fermionic gauge symmetry very similar to that of the electromagnetic potential. The gauge symmetry manifests itself in the Hamiltonian analysis by the presence of first-class constraints, whereas the first-order nature gives rise to second class constraints. It is the entanglement of these two types of constraints that makes the analysis particularly tricky, challenging the rule of thumb analysis to identify and count degrees of freedom (d.o.f.). 

The RS field $\psi_\mu$ is a vector-spinor whose dynamics was first described by Fierz and Pauli \cite{Fierz:1939ix}, and later simplified with the action introduced by Rarita and Schwinger in \cite{Rarita:1941mf}. In supergravity theories, the massless RS Lagrangian describes the gravitino, the superpartner of the graviton \cite{Freedman:1976xh,Deser:1976eh,VanNieuwenhuizen:1981ae,Freedman:2012zz,RauschdeTraubenberg:2020kol}. The free RS action contains a non-dynamical temporal component $\psi_0$ and is invariant under a fermionic gauge symmetry. Thus, identifying the propagating d.o.f. of the theory is a problem in constrained system rather than a simple counting of components \cite{Bergmann1961,Dirac1964,Hanson1976}.

The conventional description assigns to the massless RS field only two helicities, $\pm3/2$. 
The field $\psi^\alpha_\mu(x)$ transforms in a representation $\tfrac32\oplus\tfrac12\oplus\tfrac12$ of the Poincar\'e group. Imposing the gamma-traceless condition $\gamma^\mu \psi_\mu=0$, together with the equations of motion eliminates one of the \half modes. In order to eliminate the second \half  component it would be necessary to invoke additional restrictions. In the Lagrangian formalism it is commonly argued that a ``residual gauge symmetry'' still persists which must be fixed. Along the same lines, in the Hamiltonian approach, assuming the Dirac's conjecture as valid allows for a second gauge fixing condition. In both cases, the second \half component is eliminated \cite{Fradkin:1977wv,Senjanovic:1977vr,Pilati:1977ht,VanNieuwenhuizen:1981ae}. 

The central point of this work is that the gamma-traceless condition is a \textit{complete gauge fixing}, fully determining the system, without the need of additional gauge conditions. In the Lagrangian case, this makes the use a residual gauge transformation to remove the remaining \half field unjustified. In the Hamiltonian perspective, the need of a second gauge fixing is a consequence of using the extended Hamiltonian, which modifies the dynamics with respect to the Lagrangian, through additional indeterminate Lagrange multipliers. None of this is necessary since the gamma-traceless conditions completely determines the evolution of the system from its initial conditions.  Thus the  massless  RS  action propagates four independent modes with helicities $\pm3/2$ and $\pm1/2$. 
The same conclusion  is reached by using any other complete gauge fixings, and, as we will see, even \textit{incomplete gauge fixings}, such as the Lorenz-like gauge $\partial^\mu \psi_\mu=0$, in which case the residual gauge freedom has to be explicitly fixed.
This is the point in which our interpretation differs from the ``standard" counting.

In the Hamiltonian treatment \cite{Valenzuela:2022gbk,Valenzuela:2023aoa,Valenzuela:2023ips}, restriction to two d.o.f. can only be achieved by assuming that the secondary first-class constraints generate local symmetry transformations independent from those generated by the primary ones. The assumption that all first class constraints --primary, secondary, etc.-- generate independent symmetries was raised by Dirac and is known as the ``Dirac's conjecture" (DC) \cite{Dirac1964}. Counterexamples to Dirac's conjecture, however, have been found \cite{Cawley,Henneaux-Teitelboim}. A necessary (but not sufficient) condition for DC to hold is that second and first class constraints are not mixed in the consistency algorithm \cite{Dirac1964,Henneaux:1990au,Henneaux-Teitelboim}, which is not fulfilled in the case of RS system \cite{Valenzuela:2023aoa,Valenzuela:2022gbk}. We argue that in this case, the correct approach requires applying the \textit{total Hamiltonian dynamics} and identifying the ``Castellani chain" --a combination of primary and secondary first-class constraints \cite{Bergmann1961,Castellani:1981us}-- as the generator of gauge symmetry.

In the Lagrangian formulation, the need --or lack thereof-- to fix the residual gauge freedom depends on whether the gauge condition is complete or not. Its imposition on the system after a complete gauge condition has been chosen results in over-constraining it. To further clarify this issue, we decompose the vector-spinor $\psi^\alpha_\mu$(x) into gauge-invariant field components, one of which is the propagating \half field.  The Lagrangian analysis thus shows that four helicities of the system propagate, in agreement with the (total) Hamiltonian analysis. 

As a complementary analysis, we apply the Pauli--Lubanski operator to the RS gauge-fixed field equations. In a generic null frame and in the light-cone frame, it is shown that the helicities of the propagating modes are $\pm 3/2$ and $\pm 1/2$. Moreover, as we shall see, the propagating \half field contributes to the energy-momentum tensor. 

The findings presented here are further corroborated by the complementary analysis in \cite{FrancoisRaveraRSfod}, where the propagating d.o.f. of the massless RS model are investigated through the lens of the \emph{Dressing Field Method}, see \eg \cite{Francois2023-a,JTF-Ravera2024gRGFT,JTF-Ravera2025DFMSusyReview&Misu}, within a manifestly gauge-invariant and relational framework.

The paper is organized as follows.
Section \ref{RS model} introduces the massless RS model and examines its field content through different spin-block decompositions. We discuss the complete and incomplete gauge-fixing conditions and identify the contributions to the energy-momentum tensor from the different spin sectors.
Section \ref{helicity} investigates the helicity structure of the model in four spacetime dimensions through the action of the Pauli--Lubanski operator, identifying, in particular, the propagating \half sector.
Section \ref{Hamiltonian discussion} reviews the Hamiltonian analysis, clarifying the role of first- and second-class constraints and the implications of the Dirac's conjecture for the counting of physical d.o.f.
Finally, Section \ref{Conclusions} summarizes and discusses our findings.
Appendix \ref{bfdec} relates the Behrends--Fronsdal (also known as Ogievetsky--Sokatchev) decomposition to the refined vector-spinor decomposition presented in Section \ref{RS model}. Appendix \ref{lcsource} presents the complete RS solution and its helicity content in the light-cone frame, where the different behavior of complete and incomplete gauge conditions emerges neatly.

\section{The massless Rarita--Schwinger model}
\label{RS model}

The massless RS model for the vector-spinor $\psi_{\mu}$ is defined in flat spacetime by the action \cite{Freedman:1976xh,Deser:1976eh,VanNieuwenhuizen:1981ae,Freedman:2012zz,RauschdeTraubenberg:2020kol}
\begin{equation} \label{I}
    I_{RS}= \int d^{D} x\,L_{RS}=\int d^{D} x\;\left( -\frac{i}{2}\,
            \bar{\psi}_{\mu} \gamma^{\mu \nu \rho}\partial_{\nu} \psi_{\rho} \right)
            \,,
\end{equation}
where $\mu,\nu,\ldots=0,1,\ldots,D-1$.  Eq. \eqref{I} describes a massless field, unlike the model originally proposed by Rarita and Schwinger \cite{Rarita:1941mf}; see also \cite{Weinberg:2000cr,Valenzuela:2022gbk,Valenzuela:2023aoa}. The field equations are
\begin{equation} \label{RSeq}
    \gamma^{\mu \nu \rho}\partial_{\nu} \psi_{\rho} = 0\,,
\end{equation}
and can be equivalently rewritten as
\begin{align}
    \slashed\partial \psi_{\mu} = \partial_{\mu} (\gamma^{\nu}\psi_{\nu}) \,, \qquad \slashed\partial (\gamma^{\nu}\psi_{\nu}) = \partial^{\mu}\psi_{\mu} \,. \label{RSeq2h}
\end{align}
Note that $\dot\psi_0$ is absent from \eqref{I}, $\psi_0$ is a Lagrange multiplier and the field equations \eqref{RSeq} do not determine its time evolution. The action \eqref{I} is gauge invariant  under
\begin{equation} \label{gauge}
    \psi_{\mu} \to \psi'_{\mu} = \psi_{\mu} + \partial_{\mu} \epsilon
            \,,
\end{equation}
where $\epsilon$ is any local differentiable \half parameter.

The conserved canonical energy-momentum tensor is given by
\begin{align}
   T^{\mu\nu}_{RS\,\mathrm{can}}=&\, \eta^{\mu\nu}{L}-\frac{\partial\:{L}}{\partial (\partial_\mu\psi_\lambda)}\partial^\nu \psi_\lambda\\
   =&\,\frac{i}{2}\bar\psi_\tau\gamma^{\tau\mu\rho}\partial^\nu\psi_\rho
   -\frac{i}{2}\eta^{\mu\nu}\bar\psi_\tau\gamma^{\tau\lambda\rho}\partial_\lambda\psi_\rho\,,\label{emcan}
\end{align}
such that its $T_{\mathrm{can}}^{00}$ component coincides with the canonical Hamiltonian density,
\begin{equation}\label{hcan}
 \mathcal H_{\mathrm{can}}
 =\frac{i}{2}\left(
 \bar\psi_0\gamma^{0ij}\partial_i\psi_j
 +\bar\psi_i\gamma^{ij0}\partial_j\psi_0
 +\bar\psi_i\gamma^{ijk}\partial_j\psi_k\right)\,,
\end{equation}
where $i,j,k$ denote spatial indices. The improved (symmetric) energy-momentum tensor, by means of the Belinfante tensor addition, reads
\begin{equation}\label{emfull}
\begin{aligned}
 T^{\mu\nu}_{RS}={}&
 \frac{i}{2}\bar\psi_\tau
       \gamma^{\tau(\mu|\rho}\partial^{|\nu)}\psi_\rho
       +\eta^{\mu\nu} L_{RS}
 \\
 &-\frac{i}{4}\partial_\lambda\left(2\,      \bar\psi_\tau\gamma^{\tau(\mu|\lambda}
       \psi^{|\nu)}-
       \bar\psi_\tau\gamma^{\tau(\mu|\rho}
       \gamma^{|\nu)\lambda}\psi_\rho\right)\,.
\end{aligned}
\end{equation}

\subsection{Field content of the RS system}

In the following, we analyze the RS field $\psi_{\mu}^\alpha$, and examine which components are physical, taking into account the gauge invariance of the system.

We first decompose the field algebraically, in terms of Clifford algebra representations (``Clifford decomposition"). Then, the full decomposition into irreducible representations of the Lorentz group is given, taking into account the gauge invariance, which  allows to explicitly identify the gauge modes. 

\subsubsection{ Clifford decomposition and gauge projections}
\label{sec:Lorentz spin dec} 

Let us consider a decomposition of the identity operator acting on the vector-spinor into orthogonal projectors  as $I = P^{3/2} + P^{1/2}$, with
\begin{align}
    \left(P^{3/2}\right)_{\mu}{}^{\lambda}:= \delta_{\mu}^{\lambda}- \frac{1}{D}\gamma_{\mu} \gamma^{\lambda} \,,\qquad \left(P^{1/2}\right)_{\mu}{}^{\lambda}:= \frac{1}{D}\gamma_{\mu} \gamma^{\lambda} \,.
\end{align}
Thus, we can simply write
\begin{align} \label{1/2+3/2}
\psi_{\mu} = \rho_{\mu} + \gamma_{\mu} \kappa \,,
\end{align}
where
\begin{align} \label{kappadef}
    \rho_{\mu} := \left(\delta_{\mu}^{\lambda}- \frac{1}{D}\gamma_{\mu} \gamma^{\lambda} \right)\psi_{\lambda} \,,\qquad \kappa := \frac{1}{D}\gamma^{\mu} \psi_{\mu} \,.
\end{align}
Note that $\gamma^{\mu}\,\rho_{\mu} \equiv 0$ is an identity (not a gauge choice) and the $D\times 2^{[D/2]}$ components of $\psi_{\mu}$ (16 in the case $D=4$) are organized into the $(D-1)\times 2^{[D/2]}$ components of $\rho_{\mu}$ and the $2^{[D/2]}$ components of $\kappa$.

In terms of $\rho_{\mu}$ and $\kappa$, the Lagrangian \eqref{I} reads
\begin{align} \label{L1/2-3/3}
    & 2i\,L_{RS}= \bar{\rho}^{\mu}\slashed{\partial}\rho_{\mu} - (D-2)(D-1)\, \bar{\kappa}\slashed{\partial}\kappa -(D-2)\bar{\rho}^{\nu}\partial_{\nu} \kappa+(D-2) \bar{\kappa}\partial^{\nu} \rho_{\nu} \,, 
\end{align}
where  both $\rho_\mu$ and $\kappa$ have  Dirac-like kinetic terms. As we shall see, regardless of the gauge choice, a propagating \half mode always persists.

Varying \eqref{L1/2-3/3} with respect to $\rho_\mu$ and $\kappa$ gives
\begin{align} \label{RS3/2a}
\slashed{\partial}\rho_{\mu}- \gamma_{\mu} \slashed{\partial} \kappa -(D-2)\partial_{\mu} \kappa & =0\,,  \\ \label{RS3/2b}(D-1)\slashed{\partial}\kappa -\partial \cdot \rho=0\,.
\end{align}

Under the gauge transformations \eqref{gauge}, the fields $\rho_{\mu}$ and $\kappa$ are not invariant but transform as
\begin{align} \label{xi-xi'}
    \rho_{\mu} & \to \rho'_{\mu} =\rho_{\mu} + \left(\delta_{\mu}^{\nu} -\frac{1}{D}\gamma_{\mu} \gamma^{\nu} \right)\partial_{\nu} \epsilon\,, \\\label{zeta-zeta'}\kappa & \to \kappa'= \kappa + \frac{1}{D}\slashed{\partial}\epsilon \,.
\end{align}

At this point, to solve the field equations and determine the number of propagating d.o.f., one should choose a gauge condition. Two natural choices are: 
\begin{itemize}
\item[i)]
\textbf{Lorenz gauge condition $\partial \cdot \psi=0$}
\\
Using \eqref{1/2+3/2}, implying $\partial\cdot\psi=\partial \cdot \rho+\spartial\kappa$, eqs. \eqref{RS3/2a} and \eqref{RS3/2b} become 
\be \label{RS3/2aingauge}
\slashed{\partial}\rho_{\mu}-(D-2)\partial_{\mu} \kappa=0\,,\qquad \partial \cdot \rho=0\,,\qquad \slashed{\partial}\kappa=0\,.
\ee
Note that the alternative  condition,  $\partial\cdot\rho=0$ (instead of the Lorenz one on $\psi$), is equivalent to the Lorenz condition on $\psi$, since it leads to the same reduced system \eqref{RS3/2aingauge} of field equations.

\item[ii)] \textbf{Gamma-traceless condition $\gamma\cdot \psi=0$} \\
Since $ \kappa := \frac{1}{D}\gamma \cdot \psi$, this gauge condition, together with the field equations imply
\begin{align} \label{onlyrhoeom}
\slashed{\partial}\rho_{\mu} =0\,,\qquad \partial \cdot \rho=0\,,\qquad \kappa=0\,.
\end{align}
  
\end{itemize}

It should be noted that, in cases i) and ii), $\partial\cdot\rho=0$ follows from the field equations together with the chosen gauge condition; it is not imposed as an additional gauge condition. Vanishing divergence does not by itself exclude longitudinal solutions of the reduced field equations.

The gauges  i) and ii) allow us to clarify the meaning of the incompleteness of the gauge choice i) and its residual gauge symmetry.

Indeed, at first sight the field content of \eqref{RS3/2aingauge} is different than \eqref{onlyrhoeom}.
However, the Lorenz-like gauge in i) is \emph{incomplete}:
it fixes $\dot{\psi}_0 = \partial^i \psi_i$ (using the splitting $\mu=0,i$), but the Cauchy surface data
$\psi_0$ is still undetermined, while
$\dot{\psi}_0$ is an undetermined data in the RS action \eqref{I}.
Instead, the gauge choice ii) fixes directly $\psi_0$ in terms of $\psi_i$, so that $\psi_0$ has no independent dynamics.

To get a well-defined gauge condition in the gauge i), one should further restrict $\psi$, by using residual gauge symmetry. 
That is, by using a gauge transformation with specific parameter $\epsilon$ in the restricted gauge orbit $\partial\cdot \psi=\partial\cdot \psi'=0$, namely such that $\Box \epsilon=0$. 
It is evident that, using \eqref{zeta-zeta'}, the choice $\spartial \epsilon=-D\, \kappa$ can then be used to set $\kappa'=0$ in the transformed basis of fields, thus reducing the field equations \eqref{RS3/2aingauge} to \eqref{onlyrhoeom}.
Completeness of the gauge-fixing procedure is thus achieved, and the  dynamics is then fully deterministic. 
Note that, after this additional 
gauge choice, in this decomposition a spin-1/2 field persists in $\rho_\mu$. Indeed, setting $\kappa'=0$  amounts to determine $\slashed \partial \epsilon = -D\kappa$, so that $\rho'_\mu = \rho_\mu +\gamma_\mu \kappa + \partial_\mu \epsilon(\kappa)$, where now $\epsilon$ is a function of $\kappa$, so that the \half data are now incorporated in $\rho'_\mu$, as it can be seen from \eqref{xi-xi'}.  
Its contribution to the energy-momentum tensor, and the distinction between local terms and integrated charges, are examined in Section \ref{EM-tensor}.
Any other consistent way of fixing the residual gauge symmetry in this case is equivalent.
In particular, we could fix the residual gauge symmetry by simply fixing, consistently, $\slashed{\partial}\epsilon=0$.

These results will be further discussed in the following, and supported by the spectrum of the Pauli--Lubanski operator in Section \ref{helicity}.

\subsubsection{Refined vector-spinor decomposition}
\label{emsplit}

Eqs. \eqref{xi-xi'} and \eqref{zeta-zeta'} show that neither $\rho_\mu$ nor $\kappa$ in \eqref{1/2+3/2} are gauge-invariant. Moreover, gamma-tracelessness does not exclude a gamma-like term whose trace is compensated by a longitudinal term. To make this explicit, in this subsection we write
\begin{equation}\label{emans}
\psi_\mu = \xi_\mu+\gamma_\mu b+\partial_\mu a\,,
\end{equation}
where $\xi_\mu$ is defined such that it satisfies the double-transverse constraints:
\begin{equation}\label{xiprop}
\gamma^\mu\xi_\mu\equiv0\,,
 \qquad \partial^\mu\xi_\mu\equiv0\,.
\end{equation}
The number of components of $\psi_\mu$ are $2^{[D/2]}\,D$ off-shell, is  distributed as $(D-2)2^{[D/2]}$ components in $\xi_\mu$, $2^{[D/2]}$ in $b$, and $2^{[D/2]}$ in $a$. In particular, for $D=4$ this gives $16=8+4+4$.   This is a count of off-shell components, not of propagating d.o.f. In \eqref{emans}, $\xi_\mu$ and the spinor $b$ are gauge invariant, while the spinor $a$ transforms as $a\to a+\epsilon$ under the gauge transformation \eqref{gauge}.
Note that the contractions in \eqref{xiprop} vanish identically by construction of the off-shell decomposition \eqref{emans}. 
The gauge invariance of the $\xi_\mu$ and $b$ components can be also seen in the non-local Behrends--Fronsdal (also called Ogievetsky--Sokatchev) decomposition given in Appendix \ref{bfdec}.

The field equations \eqref{RSeq} in the new parametrization only involve the gauge invariant fields $\xi_\mu$ and $b$, and can be written as\footnote{We note that reproducing the same field equations by directly replacing the parametrization \eqref{emans} in the RS Lagrangian is subtle, as it would require taking into account the derivative constraint $\partial^\mu \xi_\mu =0$ in the variations.}  
\begin{equation}\label{emeom}
 \slashed{\partial}b=0\,,
 \qquad \slashed{\partial}\xi_\mu=(D-2)\partial_\mu b\,.
\end{equation} 
The equations in \eqref{emeom}  show that the RS system is an interacting spin-$\frac{1}{2}$--spin-$\frac{3}{2}$ system, in which the \half sector acts as a source of the \tralf sector in $\xi_\mu$. 

\subsubsection{Gauge fixing}

Note that the pure gauge component $a$ does not contribute to the field equations \eqref{emeom}, so that its dynamics is arbitrary. 
 The sector $\xi_\mu,\,b$ is gauge invariant and defines the gauge equivalence class 
$$\xi_\mu +\gamma_\mu b= [\psi_\mu]\,.$$

If we wish to fix $a$, this can be done by imposing a gauge condition.
In  fact, substituting \eqref{emans} into the definitions \eqref{kappadef} gives the off-shell correspondence
\begin{equation}\label{emmap}
 \kappa=b+\frac1D\slashed{\partial}a\,,
 \qquad
 \rho_\mu=\xi_\mu-\frac1D\gamma_\mu\slashed{\partial}a
                    +\partial_\mu a\,,
 \qquad
 \partial\cdot\rho\equiv\frac{D-1}{D}\Box a\,,
\end{equation}
where $\kappa$ and $\rho_\mu$ are in the same gauge orbits as the gauge invariant fields $b$ and $\xi_\mu$ respectively. The gauge transformation \eqref{gauge} is implemented by the change $a\to a+\epsilon$, and \eqref{emmap} reproduces both \eqref{xi-xi'} and \eqref{zeta-zeta'}.
The gamma-traceless gauge, which  corresponds to setting $\kappa=0$ in \eqref{1/2+3/2}, implies
\begin{equation}\label{emgauge}
\spartial a=-D b\,,\qquad
a=-D\spartial^{-1}b\,.
\end{equation}
Here $a$ becomes a given, non-local function of $b$. In other gauges, $a$ would take a different functional form.
For instance, the Lorenz-like gauge would yield $\Box a=-\slashed{\partial}b$, that is $a=-\slashed{\partial}^{-1}b$.
Consequently, we can see that the condition $\kappa=0$ does not set $b=0$. The gauge condition just eliminates the `redundancy' by determining the unphysical variable $a$ in terms of $b$.

For the choice \eqref{emgauge}, the gamma-traceless field in
\eqref{emans} reads,
\begin{equation}\label{emans-fixed}
\psi_\mu=\xi_\mu+\gamma_\mu b - D \partial_\mu(\spartial^{-1}b)\,.
\end{equation}
The non-locality of this expression does not affect the field equations.
Would we like to express \eqref{emans-fixed} in terms of local components, we can proceed as follows. 
On-shell, where $b$ satisfies $\slashed \partial b=0$, we may choose 
\be \label{Dpotential}
b=\spartial c\,, \quad \text{such that} \quad  \Box c=0\,,
\ee
where we introduced a new spinor variable $c$.\footnote{Note that the Dirac operator $\slashed \partial$ halves the number of components of the spinor $b$, while the d'Alembert operator $\Box$ does not. As a consequence, the new spinor $c$ carries the double number of components with respect to $b$, thus introducing an indeterminacy, not related to gauge symmetry, that does not affect $b$.}  The new variable $c$ can be seen as a potential for the propagating Dirac field $b$. In consists of $2^{[D/2]}$ Grassmann-odd valued solutions of the Klein-Gordon equation, organized in a solution of the Dirac equation by the action of the Dirac operator \eqref{Dpotential}. In particular, the existence of a Dirac kernel does not by itself imply the divergence of \eqref{emgauge}.
Here there is no gauge redundancy in the gauge invariant $\xi_\mu$ and $\gamma_\mu b$ sectors, while the pure longitudinal gauge-fixed term is defined up to shift by elements in the kernel of $\spartial$, which leave $b$ unaffected.
One may then write, in a given open patch, $\psi_\mu=\xi_\mu+\gamma_\mu \spartial c
        - D \partial_\mu c$.
We remark that the indeterminacy of $c\;\to \ \;c+\lambda$, such that, for consistency, $\spartial \lambda=0$, cannot be used to remove all components of $c$, but a half of them, due to \eqref{Dpotential}. The remaining components coincide, in fact, with those of the gauge-invariant field $b$.

\smallskip

The term $\partial_\mu b$ sources the inhomogeneous part ($\xi_\mu^{\text{I}}$) of the Dirac equation in \eqref{emeom} for $\xi_\mu=\xi_\mu^{\text{h}}+\xi_\mu^{\text{I}}$.
Using the potential introduced in \eqref{Dpotential}, we may choose
$\xi_\mu^{\mathrm I}=(D-2)\partial_\mu c$.
The gamma-tracelessness of the complete $\xi_\mu$ in \eqref{xiprop}
then implies
\begin{align}
\gamma^\mu\xi_\mu^{\mathrm h}
=-\gamma^\mu\xi_\mu^{\mathrm I}
=-(D-2)b\,.
\end{align}
To separate the free spin-$3/2$ sector from $b$, we introduce the spatially
double-transverse projection
\begin{equation}\label{plproj}
\xi_i^{\mathrm h,TT}
:=(P^{\mathrm{TT}})_i{}^j\xi_j^{\mathrm h}\,.
\end{equation}
Here $P^{\mathrm{TT}}$ is the spatial double-transverse projector,
which ensures
$\partial^i\xi_i^{\mathrm h,TT}=0$ and
$\gamma^i\xi_i^{\mathrm h,TT}=0$.
The homogeneous Dirac equation also implies
$\slashed\partial\xi_i^{\mathrm h,TT}=0$.
This identifies the free spin-$3/2$ sector. The explicit projector
and the corresponding helicity calculation are given in
Appendix \ref{lcsource}.

\subsection{Energy-momentum tensor in the refined decomposition}
\label{EM-tensor}

On-shell, the RS Lagrangian vanishes.
Substitution into the original canonical tensor \eqref{emcan}, using \eqref{emeom} and its adjoint, for $D>2$ yields
\begin{equation}\label{emcanab}
\begin{aligned}
 T^{\mu\nu}_{RS\,\mathrm{can}}
 ={}&\frac{i}{2}\Bigl[
 \bar\xi_\rho\gamma^\mu\partial^\nu\xi^\rho
 -{(D-1)(D-2)}\bar b\gamma^\mu\partial^\nu b
 -{(D-2)}\bar\xi^\mu\partial^\nu b
 +{(D-2)}\bar b\partial^\nu\xi^\mu\Bigr]
 \\
 &+\frac{i}{2}\partial_\lambda\Bigl[
 (\bar\xi_\tau-\bar b\gamma_\tau)
       \gamma^{\tau\mu\lambda}\partial^\nu a
 +\bar a\gamma^{\lambda\mu\tau}
       \partial^\nu(\xi_\tau+\gamma_\tau b+\partial_\tau a)
 \Bigr]\,.
\end{aligned}
\end{equation}
This on-shell expression  is found without fixing the gauge.  The first line depends on the gauge invariant fields $\xi_\mu$, $b$, while the gauge mode, $a$, only appears in the last line, which is a total derivative.   On a fixed-time
slice $\Sigma$, the canonical translation charges
$P^\nu_{\mathrm{can}}=\int_\Sigma {d^{D-1}x}\,T^{0\nu}_{RS\,\mathrm{can}}$
therefore have the components
\begin{equation}\label{emcp0}
\begin{aligned}
 P^0_{\mathrm{can}}={}&-\frac{i}{2}\int_\Sigma {d^{D-1}x}\,\Bigl[
 \bar\xi_\rho\gamma^0\dot\xi^\rho
 -{(D-1)(D-2)}\bar b\gamma^0\dot b
 -{(D-2)}\bar\xi^0\dot b+{(D-2)}\bar b\dot\xi^0\Bigr]
 \\
 &-\frac{i}{2}\oint_{\partial\Sigma}dS_j\,\Bigl[
 (\bar\xi_\tau-\bar b\gamma_\tau)
       \gamma^{\tau0j}\dot a
 +\bar a\gamma^{j0\rho}\dot\psi_\rho\Bigr]\,,
\end{aligned}
\end{equation}
\begin{equation}\label{emcpi}
\begin{aligned}
 P^i_{\mathrm{can}}={}&\frac{i}{2}\int_\Sigma {d^{D-1}x}\,\Bigl[
 \bar\xi_\rho\gamma^0\partial^i\xi^\rho
 -{(D-1)(D-2)}\bar b\gamma^0\partial^i b
 -{(D-2)}\bar\xi^0\partial^i b+{(D-2)}\bar b\partial^i\xi^0\Bigr]
 \\
 &+\frac{i}{2}\oint_{\partial\Sigma}dS_j\,\Bigl[
 (\bar\xi_\tau-\bar b\gamma_\tau)
       \gamma^{\tau0j}\partial^i a
 +\bar a\gamma^{j0\rho}\partial^i\psi_\rho\Bigr]\,,
\end{aligned}
\end{equation}
where $\psi_\rho$ is the complete field \eqref{emans}. Here $i,j=1,\ldots,D-1$ and $dS_j=n_j\,dS$ is the outward-oriented area element on the $(D-2)$-dimensional boundary $\partial\Sigma$.
Note that $a$ only appears in   terms that do not contribute to the bulk integral charges.
Thus all explicit dependence on
$a$ in \eqref{emcp0}-\eqref{emcpi} is confined to the boundary, while the bulk integrals depend only on the gauge-invariant fields $\xi_\mu$ and $b$.
 The improved charges obtained
from \eqref{emfull} agree with the canonical ones up to  surface terms.

\smallskip

We can thus see that the contribution of the \half RS field sector to the energy-momentum tensor \eqref{emcanab} does not vanish, which suggests physical effects that may manifest in different scenarios. This can be  particularly relevant in the coupling to gravity, as it would source the gravitational field equations. 

\section{Helicity structure and spin content in $D=4$}
\label{helicity}

Let us examine the helicity content of the field $\psi_\mu$, as given in \eqref{emans}, in more detail. Here, in particular, we show that the $\gamma_\mu{b}$ component in that
decomposition carries helicity $\pm 1/2$, while the $\xi_\mu$ component carries the spin-$\frac{3}{2}$ (in the spatially double-transverse sector of its homogeneous part, see \eqref{plproj}). For concreteness, we analyze the case of four spacetime dimensions.

In the case of massless fields, the helicities are given by the eigenvalues of the Pauli--Lubanski operator $\mathcal W_\mu$, defined as 
\be 
\mathcal W_\mu=-\tfrac12\epsilon_{\mu\tau\lambda\sigma}J^{\tau\lambda}P^\sigma\,,
\ee where 
$$\left(J^{\tau\lambda}\right)_{\nu\alpha}{}^{\rho\beta}= -\frac i2 \delta_\nu^\rho \left(\gamma^{\tau\lambda}\right)_{\alpha}{}^\beta -
i \left(\delta_\nu^\tau \eta^{\lambda\rho}-\delta_\nu^\lambda \eta^{ \nu\rho}\right)\delta_\alpha^\beta\,,\quad P_\sigma= -i \partial_\sigma \,,$$  $J$ and $P$ denoting the Lorentz and translation generators of the Poincar\'e group respectively. 
More precisely, the helicities $h_{(\ell)}$ are read from the  Pauli--Lubanski characteristic equation,
\begin{equation}\label{helgen}
 \mathcal W^\mu\Phi_{(\ell)}
 =h_{(\ell)}P^\mu\Phi_{(\ell)}\,.
\end{equation}

For this analysis we work on-shell in $D=4$, and  consider the Fourier expansion
\be \label{Fourier}
\psi_\mu(x)
=
\int \frac{d^3\vec p}{(2\pi)^3\,2E_{\vec p}}\,
v_\mu(\vec p)\,e^{ip\cdot x}\,,
\qquad
p^\mu=(E_{\vec p},\vec p)\,,
\qquad
E_{\vec p}=|\vec p|\,,
\ee
at a generic nonzero null momentum $p^\mu=(E,\vec p)$, $E=|\vec p|$. With an abuse of notation, we will refer to the components of the Fourier transformed vector-spinor $v_\mu$ with the same names   as the ones of the original ones, that is
\begin{align}
 \label{vp}   v_\mu(p)= \xi_\mu(p) + \gamma_\mu b(p) + p_\mu a(p)\,.
\end{align}
In terms of them,  the field equations \eqref{emeom} read
\begin{align}
\label{emeomp}
\slashed{p}\,b=0\,,
 \qquad \slashed{p}\,\xi_\mu=2p_\mu b\,.
\end{align}
The action of the Pauli--Lubanski operator on the Fourier-transformed on-shell vector-spinor gives\footnote{Here $\eta_{\mu\nu}. =\operatorname{diag}(-,+,+,+)$, $\epsilon_{0123}=+1$, $\gamma_5=i\gamma_0\gamma_1\gamma_2\gamma_3$, and $P_\mu=-i\partial_\mu$. For simplicity, we omit the spinor indices in expressions such as \eqref{plraw}.} 
\begin{equation}\label{plraw}
 (\mathcal W^\mu v)_\nu
 =\frac12\gamma_5(\gamma^\mu\slashed p-p^\mu)v_\nu
  +i\epsilon^\mu{}_{\nu\rho\sigma}p^\sigma v^\rho\,.
\end{equation}

For the contribution $\gamma_\mu b$ in \eqref{vp}, the equations
\eqref{emeomp} imply
$\slashed p\,\gamma_\nu b=2p_\nu b$. 
Then, substitution into \eqref{plraw} yields
\begin{equation}\label{plgamma}
 \begin{aligned}
 \bigl(\mathcal W^\mu(\gamma b)\bigr)_\nu
 &=\frac12\gamma_5(\gamma^\mu\slashed p-p^\mu)\gamma_\nu b
   +i\epsilon^\mu{}_{\nu\rho\sigma}p^\sigma\gamma^\rho b\\
 &=\frac12p^\mu\gamma_5(\gamma_\nu b)\,.
 \end{aligned}
\end{equation}
Thus, since $\gamma_5$ has $\pm1$ eigenvalues, the gauge-invariant vector-spinor component
$\gamma_\nu b$ carries helicities $\pm 1/2$.

The Pauli--Lubanski analysis to obtain the helicity for $\xi_\mu$ in the decomposition \eqref{emans} is more involved. It identifies the helicity of free modes in $\xi_\mu$; the \tralf $\xi_\mu$ component in \eqref{emans} is not a free field, as it is sourced by $b$ as in eq. \eqref{emeomp}.
The helicities $\pm 3/2$ in the field $\xi_\mu$ are revealed by decomposing it into its homogeneous and inhomogeneous parts and acting with the spatially double-transverse projector on the former. Appendix \ref{lcsource} presents this projected calculation at arbitrary nonzero null momentum, followed by the helicity analysis of the complete solution in the light-cone frame.

\section{Main takeaways from the Hamiltonian formalism}
\label{Hamiltonian discussion} 

The number of physical (propagating) d.o.f. in a field theory corresponds to the number of fields whose time evolution is determined by the dynamical equations. In a well-defined system, this is in correspondence with the number of initial conditions --initial data-- that is necessary and sufficient to obtain a unique solution of the Euler--Lagrange equations. For example, a scalar field satisfying the wave equation $\Box \phi = j$ requires specifying $\phi$ and $\dot{\phi}$ on an initial spacelike surface (Cauchy surface), and this corresponds to 1 propagating d.o.f. \cite{Hell:2026blj}. The fact that the Cauchy surface requires distinguishing between spacelike and timelike directions makes the covariant analysis inadequate for the purpose of counting the d.o.f.
In addition to this,  implementing covariant conditions such as the Lorenz gauge, $\partial^{\mu} A_{\mu}\ = 0$ (or $\partial^{\mu} \psi_{\mu}= 0$ in the RS case), requires a gauge parameter $\Lambda\sim -\frac{1}{\Box}\varphi$, which is nonlocal in time and therefore inconsistent with a well-posed initial data problem. For these reasons, it is convenient to pass to a space-time split analysis, which is most efficiently implemented in the Hamiltonian approach. For the RS case, this was presented in \cite{Valenzuela:2022gbk,Valenzuela:2023aoa}, whose results we outline here.

\medskip

The discussion of gauge freedom, gauge fixing and counting of d.o.f. can be presented in Lagrangian or in Hamiltonian forms. These two approaches are compatible when the Hamiltonian evolution is dictated by the total Hamiltonian (in the constrained Hamiltonian systems language), and they may differ when, instead, the Dirac (extended) Hamiltonian is considered following the assumption of the Dirac's conjecture: that secondary first-class constraints generate transformation of unphysical d.o.f. (or a ``bad physical change", in the language of \cite{Pitts:2013uxa}).

The counting of d.o.f. can be made following the standard method developed by Bergmann and Dirac, based on the Hamiltonian analysis \cite{Bergmann1961,Dirac1964,Hanson1976}. In the simplest cases, the number of propagating d.o.f.,\footnote{In the case of a field theory, this counting refers to the number of d.o.f. per point in space.} $n$, is given by \cite{Henneaux:1990au}
\begin{equation} \label{n}
    n=\frac{N-2\times F-S}{2}\,,
\end{equation}
where $N$ is the number of dimensions of phase space, while $F$ and $S$ are the numbers of first and second-class constraints, respectively.

All constraints represent restrictions in the phase space indicating that not all coordinates and momenta are really independent variables. First-class constraints form a closed algebra under Poisson brackets and they not only represent relations among $q$'s and $p$'s, they also correspond to generators of local symmetries (gauge generators). Second-class constraints, instead, do not form a closed algebra under Poisson brackets and represent restrictions in phase space where the evolution does not take place. The first-class constraints discount twice the number of dimensions as the second-class ones, because they generate gauge transformations that require additional constraints to fix the gauge freedom. Here there is a subtlety because it is not guaranteed that every first-class constraint corresponds to an independent gauge generator. In \cite{Dirac1964}, Dirac conjectured that {\it every first-class constraint generates distinct transformations that do not change physical state}. Consequently, Dirac proposed the \textit{extended Hamiltonian}, whose dynamics is not necessarily equivalent to the Lagrangian dynamics \cite{Pons:2004pp}. 

However counterexamples to Dirac's conjecture (DC) were found \cite{Cawley,Henneaux-Teitelboim}, and it was proven that the general expression for the symmetry generators consists of a linear combination of the primary first-class constraint and its descendants with the gauge parameters time derivatives as coefficients Anderson--Bergmann--Castellani chain\footnote{It was shown that first-class constraints, primary ($\phi_{1}$), and their descendants, secondary ($\phi_{2}$), tertiary ($\phi _{3}$), etc., give rise to a gauge generator of the form $G= \Sigma_{i}\lambda ^{(i)}\phi_{i}$.} \cite{Anderson:1951ta,Castellani:1981us}. 
Thus, several authors have argued that only the primary first-class constraints generate independent gauge transformations, while those obtained by their time evolution --secondary, tertiary, etc.-- do not and therefore should not discount additional d.o.f. 

In \cite{Henneaux:1990au,Henneaux-Teitelboim}, a proof of DC is provided which requires that the time evolution of a first-class constraint should be an element of the first-class algebra. In the case of the RS system,  this condition is not satisfied: the evolution of the primary first-class constraint includes a second-class one \cite{Valenzuela:2023aoa,Valenzuela:2022gbk}, and therefore the DC in this case cannot be mathematically justified. As a consequence, invoking DC leads to a dynamics of the d.o.f. given by the Dirac extended Hamiltonian which is not equivalent to that obtained from the Euler--Lagrange equations. 

Let us consider, for definiteness, the $D=4$ case. The counting of d.o.f. then is as follows:\\
$\psi_{\mu}^{\alpha}$ and $\pi^{\mu}_{\alpha}$: 16 components each, that is 32 components;\\
$\pi^{0}_{\alpha}\approx 0$: 4 first-class primary constraints;\\
$\xi^{i}_{\alpha} \approx 0$: 12 second-class constraints;\\
$\varphi_{\alpha}\approx 0$: 4 first-class secondary constraints.\\
Hence, the counting in this case reads
\begin{equation} \label{dof}
    n=\frac{32-2\times 4-12-4}{2}=4\,.
\end{equation}
This corresponds to two massless spinors of two helicities each. As we show in Section \ref{helicity} and Appendix \ref{lcsource}, the Pauli--Lubanski operator allows identifying the helicities as $\pm 3/2$ and $\pm1/2$ (for details, see also \cite{Valenzuela:2022gbk,Valenzuela:2023aoa}). The Hamiltonian counting \eqref{dof} matches that in the Lagrangian formulation, as well as in the manifestly gauge-invariant dressed formulation in \cite{FrancoisRaveraRSfod}.

\section{Discussion and conclusions}
\label{Conclusions}

We have revisited the counting of physical d.o.f. of the classical massless RS model. 
The Lagrangian, Hamiltonian, and Pauli--Lubanski analyses consistently identify four propagating modes, carrying helicities $\pm3/2$ and $\pm1/2$.
Complementary conclusions are recovered via the Dressing Field Method in \cite{FrancoisRaveraRSfod}. 

In the Lagrangian description, we examined in detail the issue of gauge-fixing of this redundant system, and the use of residual gauge transformations, which is often invoked to be necessary. We emphasize the distinction between complete gauge conditions,  which fully resolve the redundancy of the system, and incomplete ones, which leave undetermined the dynamics of the physical fields  and thus require residual gauge fixing. In this regard,  the Lorenz condition is incomplete, it does not completely resolve the indeterminacy, and requires imposing a residual gauge fixing to make the classical dynamical evolution deterministic. On the other hand, the gamma-traceless condition is complete. After imposing it, the dynamics is   fully determined by the Cauchy data of the system, without further restrictions. This condition removes the gamma-trace component of the RS field, but the resulting equations still propagate a physical branch with helicities $\pm1/2$ 
(gamma-tracelessness is not equivalent to spatial transversality). 
Fixing the residual symmetry in this case would over-constrain the phase space to a reduced sector of the physical states allowed by the Lagrangian dynamics. 
The above result is confirmed by solving the field equations when the field components are split into gauge-invariant modes (the double-transverse mode $\xi_\mu$ and the spin-1/2 mode $b$), and the pure gauge longitudinal mode $a$ (as given by \eqref{emans}).

These conclusions are consistent with the total Hamiltonian description  \cite{Valenzuela:2022gbk,Valenzuela:2023aoa}. The analysis of the constrained dynamics requires a particular care especially when the evolution of a primary first-class constraint involves  second-class constraints, as it happens for the RS system. A similar phenomenon is absent in other gauge systems like Maxwell or Yang--Mills, where second-class constraints do not arise in the Dirac algorithm. Here a second-class constraint appears due to the first-order nature of the Lagrangian, as it is the case in other systems involving spinors. Note that the mixing of first- and second-class constraints in the algorithm is excluded in the hypotheses of the proof, given in \cite{Henneaux-Teitelboim}, of the Dirac's conjecture, so that the proof does not apply to the RS system.
Considering the extended Hamiltonian as generator of the dynamical evolution is questionable in this case, because it makes the Hamiltonian dynamics not equivalent to the Euler--Lagrange equations.

When the RS term is embedded in supergravity, the \half contribution enters the nonlinear supersymmetry transformations (see also \cite{JTF-Ravera2024-SUSY}). 
The consequences of having this as a propagating field in supergravity have to be investigated and will be the object of a forthcoming paper \cite{ARVZwip}.

The present analysis is classical and local. The status of these modes after quantization, in scattering observables, or in the presence of boundaries and specified falloff conditions remains a separate question.

\section*{Acknowledgments}

We thank L. Castellani, R. D'Auria, J. Gomis, R. Noris, J. M. Pons, and M. Trigiante for helpful discussions. 
We also thank J. François for exchange of viewpoints on the issue of the physical degrees of freedom in the massless Rarita--Schwinger model.
L.R. is supported by the project GrIFOS, YOUR MSCA SoE, CUP E13C24003600006. This study was supported by the European Union - NextGenerationEU, under the Italian National Recovery and Resilience Plan (PNRR), Mission 4 Component 2 Investment 1.2, funding scheme ``Young Researchers" (D.D. 201 del 3.7.2024). This work was also supported by ANID/FONDECYT grants 1230112, 1241835, 1252053 and 1262197. 

\appendix

\section{Behrends--Fronsdal decomposition and gauge invariant components}
\label{bfdec}

The refined vector-spinor decomposition \eqref{emans} and the Behrends--Fronsdal decomposition below provide complementary ways of characterizing the gauge-invariant content of the vector-spinor $\psi_\mu$. 
While the former provides a local parametrization in terms of non-orthogonal components, the latter relies on a complete set of mutually orthogonal projectors whose construction involves the inverse Dirac operator. 
For completeness, in this appendix we give the Behrends--Fronsdal decomposition and its relation to the refined decomposition.

The standard Behrends--Fronsdal decomposition
\cite{Behrends:1957rup,Ogievetsky:1976qs,VanNieuwenhuizen:1981ae,Valenzuela:2023aoa}
makes the correspondence with \eqref{emans} explicit. On an off-shell
domain where $\spartial$ is invertible, introduce
\begin{equation}\label{bfops}
 w_\mu:=\spartial^{-1}\partial_\mu\,,\qquad
 \hat\gamma_\mu:=\gamma_\mu-w_\mu\,,\qquad
 \theta_\mu{}^\nu:=\delta_\mu{}^\nu-w_\mu w^\nu\,.
\end{equation}
The following identities hold, in any dimension $D>2$,
\begin{equation}\label{bfalg}
 \hat\gamma_\mu\hat\gamma^\mu=D-1\,,\qquad
 w_\mu w^\mu=1\,,\qquad
 \hat\gamma_\mu w^\mu=0\,,\qquad
 \gamma^\mu w_\mu=1\,,\qquad
 \{\hat\gamma^\mu,\spartial\}=0\,.
\end{equation}
Three mutually orthogonal projectors are
\begin{equation}\label{bfproj}
 \mathbb P^{TT}{}_\mu{}^\nu
 =\theta_\mu{}^\nu-\frac{\hat\gamma_\mu\hat\gamma^\nu}{D-1}\,,
 \qquad
 \mathbb P^N{}_\mu{}^\nu=\frac{\hat\gamma_\mu\hat\gamma^\nu}{D-1}\,,
 \qquad
 \mathbb P^L{}_\mu{}^\nu=w_\mu w^\nu\,,
\end{equation}
with $\mathbb P^{TT}+\mathbb P^N+\mathbb P^L=\mathds1$. Consequently, the RS field can be uniquely decomposed into three projected components as 
\begin{equation}\label{bfsplit}
\begin{aligned}
\psi_\mu&=\xi_\mu+\hat\gamma_\mu\zeta + w_\mu\lambda\,,\\
\xi_\mu&=(\mathbb P^{TT}\psi)_\mu\,,\qquad
\zeta=\frac{\hat\gamma^\mu\psi_\mu}{D-1}\,,\qquad \lambda=w^\mu\psi_\mu\,,
\end{aligned}
\end{equation}
so that $\hat\gamma_\mu\zeta=(\mathbb P^N\psi)_\mu$ and
$w_\mu\lambda=(\mathbb P^L\psi)_\mu$.
Contracting \eqref{bfsplit} and \eqref{emans} with $\gamma^\mu$ and
$w^\mu$, respectively, establishes the correspondence
\begin{equation}\label{bfmap}
 \begin{aligned}
 (D-1)\zeta+\lambda&=D b+\spartial a\,,\qquad
 \lambda=b+\spartial a\,,\\
 \zeta&=b\,,\qquad
 a=\spartial^{-1}(\lambda-\zeta)\,.
 \end{aligned}
\end{equation}
Hence, the gauge invariant double-transverse components ($\xi_\mu$) are the same in \eqref{emans} and \eqref{bfsplit}. Also, the spin-1/2 pieces, $b$ and $\zeta$, match in both parametrizations, while the redundant longitudinal components, $\lambda$ and $a$, differ. The parametrization \eqref{emans} has, however, the virtue of being local in the gauge-invariant sector.

\section{Helicities of the massless RS field}
\label{lcsource}

In Section \ref{helicity}, we determined the helicities of the
\half sector using the Pauli--Lubanski operator, deferring
the corresponding calculation for the \tralf sector to this
appendix. Here we present that calculation in $D=4$, followed
by an analysis of the complete RS solution in the light-cone frame.

For the homogeneous solution discussed in Section \ref{emsplit}, the Dirac equation, gamma trace and divergence take the following Fourier form in $D=4$. Here, the Fourier transformed modes keep the same names as their counterpart fields in the coordinate space. Thus we get
\begin{equation}\label{plhom}
 \slashed p\,\xi_\nu^{\mathrm h}=0\,,\qquad
 \gamma^\nu\xi_\nu^{\mathrm h}=-2b\,,\qquad
 p^\nu\xi_\nu^{\mathrm h}=0\,.
\end{equation}
At nonzero null momentum $p^\mu=(E,\vec p)$, with $E=|\vec p|$, the projector introduced in \eqref{plproj} is explicitly
\begin{equation}\label{plops}
 \Pi_i{}^j:=\delta_i{}^j-\frac{p_i p^j}{|\vec p|^2}\,,\qquad
 (P^{\mathrm{TT}})_i{}^j
 :=\Pi_i{}^j-\frac12\Pi_i{}^k\gamma_k\gamma^\ell\Pi_\ell{}^j\,.
\end{equation}
Here $\Pi$ projects onto spatial directions orthogonal to $\vec p$, while the second term in $P^{\mathrm{TT}}$ removes the gamma trace within that transverse subspace. Applying \eqref{plraw} to $\xi_\nu^{\mathrm h}$ and using \eqref{plhom} gives
\begin{equation}\label{plcov}
 \Pi_i{}^j(\mathcal W^\mu\xi^{\mathrm h})_j
 =-\frac32p^\mu\gamma_5\Pi_i{}^j\xi_j^{\mathrm h}
  -2p^\mu\gamma_5\Pi_i{}^j\gamma_jb.
\end{equation}
The term proportional to $b$ vanishes after applying $P^{\mathrm{TT}}$, since $P^{\mathrm{TT}}\Pi=P^{\mathrm{TT}}$ and $(P^{\mathrm{TT}})_i{}^j\gamma_j=0$. The resulting projected action is
\begin{equation}\label{pltrans}
 (P^{\mathrm{TT}})_i{}^j(\mathcal W^\mu\xi^{\mathrm h})_j
 =-\frac32\gamma_5p^\mu\xi_i^{\mathrm h,TT}\,.
\end{equation}
For $\gamma_5\xi_i^{\mathrm h,TT}=\pm\xi_i^{\mathrm h,TT}$, the proportionality constants are $\mp3/2$, giving helicities $\pm3/2$. The projection on the output is essential: the unprojected Pauli--Lubanski action need not preserve the spatially double-transverse subspace.

\subsection{Light-cone frame analysis and discussion of gauge fixings}

We now turn to the complete solution and specialize to the $D=4$ light-cone frame. With the conventions of \eqref{plraw}, the momentum is
\begin{equation}\label{lcframe}
 p^\mu=(E,0,0,E)\,,\qquad p_\mu=(-E,0,0,E)\,,\qquad E>0 \,.
\end{equation}
In this frame, it is useful to introduce the following spinor projectors:
\begin{equation}\label{lcpi}
\pi_\pm:=\frac12(1\pm\gamma^0\gamma^3) \,,
\end{equation}
that satisfy $\pi_\pm^2=\pi_\pm$, $\pi_+\pi_-=0$ and
$\pi_++\pi_-=1$. Their commutation properties with the gamma-matrices $\gamma^\mu=(\gamma^0, \gamma^A,\gamma^3)$, with $A=1,2$, are 
\begin{align}
\gamma^0\pi_\pm= \pi_\mp \gamma^0\,,\quad \gamma^3\pi_\pm= \pi_\mp \gamma^3\,,\quad\gamma^A\pi_\pm= \pi_\pm \gamma^A\,.
\end{align}
In terms of them, 
\begin{equation}\label{lcDir}
 \slashed p 
 =2E\gamma_0\pi_+ \,,
\end{equation}
and the field equations \eqref{RSeq2h} become:
\begin{align}
 \label{RSinLC}
 \pi_+v_A=0\,,\qquad v_0=-v_3\,,\qquad
 \gamma^A v_A=0\,.   
\end{align}
The last relation is equivalent to $v_2=\gamma^{12}v_1$. Then, out of the 16 components of the spinor field $v_\mu$ in momentum space, only 6 components are not restricted by the field equations: the four components of $v_3$ (or equivalently of $v_0= -v_3$) and the two components of the projected transverse spinor $v_1=\pi_- v_1$ (or equivalently of $v_2= \gamma^{12}v_1$).  
The physical d.o.f. will be a subset of the above components that remain after fixing the gauge redundancy of the system.

Let us now evaluate the action of the Pauli-Lubanski vector \eqref{plraw} on the six independent components of the solution. In the light-cone frame, the helicities of massless modes can be read from the application of the time component $\mathcal{W}^0$ (or, equivalently, of  the longitudinal one  $\mathcal{W}^3$):
\begin{align}
    (\mathcal{W}^0 v)_\mu= E\, h_{(\mu)} v_\mu\,,
\end{align}
where $h_{(\mu)}$ denotes the helicity of the component $v_\mu$.

Using \eqref{RSinLC}, we get 
 \begin{align}
\label{lcpreW} (\mathcal W^0v)_0 =-\frac{iE}{2}\gamma^{12}v_0\,, \quad
 (\mathcal W^0v)_3=-\frac{iE}{2}\gamma^{12}v_3\,,\quad 
 (\mathcal W^0v)_A=-\frac{3iE}{2}\gamma^{12}v_A\,.
 \end{align}
In our convention, $\gamma_5=i\gamma_0\gamma_1\gamma_2\gamma_3$,
\begin{equation}\label{lcspin}
 \gamma^{12}= i \gamma_5 \gamma^0\gamma^3=i\gamma_5(\pi_+-\pi_-)\,,\quad \text{so that} \quad
 \gamma^{12}\pi_\pm=\pm i\gamma_5\pi_\pm\,.
\end{equation}
Consequently, applying \eqref{lcspin}, the helicity operator $\widehat h:=\mathcal W^0/E$ (whose eigenvalues are the helicities of the corresponding eigenstates) acts on the transverse components $v_A$ as
\begin{equation}\label{lcprehel}
 (\widehat h v)_A=-\frac32\gamma_5v_A\,,
\end{equation}
which means that the transverse modes $v_{A}$ carry helicities $h_{(A)}= \pm 3/2$.
On the other hand, the four components of the longitudinal mode have helicities $\pm 1/2$: 
\begin{equation}\label{lcprehel2}
  (\widehat h v)_3
= \frac12\gamma_5(\pi_+-\pi_-) v_3\,.
\end{equation}
We still have to fix the redundancy present in the RS system by imposing a gauge condition. 

Let us inspect the two cases of a complete and an incomplete gauge condition:
\begin{itemize}
\item
In the light-cone frame, the (complete) gauge condition $\gamma_\mu\psi^\mu=0$, reads
\begin{align} \label{gamma-v}   
-\gamma_0v_0+\gamma_3 v_3 +\gamma_A v_A=0 \,,
\end{align}
and, since in the light-cone frame $\gamma_A v_A=0$ and $v_0=-v_3$, \eqref{gamma-v} implies 
\begin{align}   
\pi_+ v_3=0= - \pi_+ v_0 \,.
\end{align}
Then, in this gauge the equations of motion reduce to
\begin{align}    
v_2 = &\gamma_{12} v_1\,,\label{v12'}\\ 
v_0=&-v_3\label{v03}\,,\\
\pi_+ v_\mu=& 0\,.\label{pmu1}
\end{align}
Using this restriction in \eqref{lcprehel2} finally gives
\begin{align}\label{w0}
(\mathcal{W}_0 v)_3= \frac 12 E \gamma_5 v_3 =-E h_{(3)}v_3 \quad \Rightarrow\quad   (\widehat h v)_3= \pm \frac 12 v_3 \,,
\end{align}
showing that the two remaining gauge-fixed modes in $v_3=-v_0$ also carry helicities $h_{(3)}=\pm 1/2$.

This analysis shows that in the $\gamma \cdot \psi=0$ gauge, the two modes in $v_2= \gamma_{12}v_1$ carry helicities $\pm 3/2$, and the two physical modes in $v_0=-v_3$ carry helicities $\pm 1/2$. The total number of physical field components, after having imposed the gauge condition, is four.

\item The (incomplete) gauge condition $\partial_\mu\psi^\mu=0$, in the light-cone frame in momentum space is
\begin{align} \label{incLC}p^\mu v_\mu=0 \quad \text{ that is } \quad  
v_0+v_3=0 \,,
\end{align}
which is also one of the field equations \eqref{RSinLC}, so that imposing this gauge condition does not restrict the solution space in the light-cone frame. This feature explicitly highlights the discussion in Section \ref{sec:Lorentz spin dec}: The incomplete gauge condition does not remove the gauge redundancy and, to identify the physical helicities of the longitudinal modes $v_0=-v_3$, it is necessary to impose an extra condition to fix the residual gauge freedom, $\psi_\mu \rightarrow \psi_\mu'= \psi_\mu +\partial_\mu \varepsilon$, where the parameter satisfies $\Box \varepsilon =  \slashed \partial \slashed \partial \epsilon =0$, so that $\partial^\mu \psi_\mu'=\partial^\mu \psi_\mu=0$. Since in the light-cone frame  the condition $\Box \varepsilon =0$ is identically satisfied,\footnote{Indeed, in the light-cone frame $\Box=p^\mu\,p_\mu=0$, so that $\Box \varepsilon = \slashed\partial\slashed\partial \varepsilon = 0$, for any massless parameter $\epsilon$.
} this does not restrict the parameter $\epsilon$. In the momentum space, the gauge transformation reads
\begin{align}v'_\mu= v_\mu+ p_\mu \epsilon\,,
\end{align}
that is, for the longitudinal component $v_3$,
\begin{align}v'_3= v_3+ E\, \epsilon\,.
\end{align}
Choosing a parameter $\epsilon$ satisfying the Dirac equation gives the minimal effective restriction in the still redundant system after having imposed the incomplete gauge condition \eqref{incLC}. The  condition $\slashed\partial \epsilon=0$ 
amounts to 
\begin{align}
\label{condepsfin}
\pi_+\epsilon=0\,, \quad \text{that is}\quad \epsilon=\pi_-\epsilon\,.
\end{align}
This 
implies that  the residual gauge freedom can be used to set to zero only  the $\pi_-$ projection of $v_3$ (and of $v_0$), without imposing any restrictions on the other projection: 
\begin{subequations}\begin{align}
\pi_- v_3'=& \pi_-v_3 +E \epsilon =0\,, \text{ while} \\
\pi_+ v_3'=& \pi_+v_3 \,.
\end{align}
\end{subequations}
After having exploited the gauge freedom, eq. \eqref{lcprehel2} gives, for the respective chiral eigenstates,
\begin{equation}
  (\widehat h v')_3
  = \frac{1}{2}\gamma_5\pi_+v'_3
  = \frac{1}{2}\gamma_5 v'_3
  = \pm\frac{1}{2}v'_3 \quad \Rightarrow (\widehat h v')_3= \pm \frac 12 v'_3 \,.
\end{equation}
Thus, with \eqref{condepsfin}, we recover the same
helicity counting as in the gamma-traceless gauge,
namely two transverse modes of helicities $\pm 3/2$
and two longitudinal modes of helicities $\pm 1/2$.

One could choose to use an unconstrained spinor parameter $\epsilon$, and fix the residual gauge freedom as $v_0=0=-v_3$, thus completely eliminating longitudinal modes (as in \cite{VanNieuwenhuizen:1981ae}); but this is a very strong restriction to impose on the system.
On the other hand, requiring the milder condition $\pi_+ v_3=-\pi_+ v_0=0$ is enough to fully determine the helicities propagating in the model, and it reproduces exactly the counting performed in the complete gauge-condition case.

\end{itemize}

\bibliography{physicaldof.bib}

\end{document}